\documentclass[11pt]{article}
\usepackage[letterpaper,margin=1in]{geometry}
\usepackage[T1]{fontenc}
\usepackage{lmodern,microtype}
\usepackage{amsmath,amssymb,graphicx,booktabs,array}
\usepackage{xcolor}
\usepackage{caption}
\definecolor{Deep}{HTML}{141414}
\definecolor{Sea}{HTML}{243E61}
\colorlet{Clay}{Deep}
\definecolor{Sub}{HTML}{252525}
\newcommand{\panelbar}[3]{\rule[-3pt]{0pt}{13pt}\normalfont\bfseries\fontsize{9.3}{11}\selectfont #3}
\newcommand{\primary}[1]{{\color{Deep}\bfseries #1}}
\newcommand{\grp}[2]{\multicolumn{#1}{c}{\bfseries #2}}
\newcommand{\thead}[1]{{\bfseries\color{Deep}#1}}
\newcommand{\tformat}{\centering\fontsize{9.7}{11.2}\selectfont\setlength{\tabcolsep}{3.1pt}\renewcommand{\arraystretch}{1.19}}
\usepackage[colorlinks=true,linkcolor=Sea,citecolor=Sea,urlcolor=Sea]{hyperref}
\hypersetup{
  pdftitle={When Code Models Inherit Mistakes: A Counterfactual Study of Error Transfer in LLM-Based Program Repair},
  pdfauthor={Yuvraj Verma},
  pdfsubject={Measuring draft-specific error transfer in code generation and program repair},
  pdfkeywords={large language models, program repair, code generation, error transfer, anchoring, counterfactual evaluation, MBPP+, HumanEval+},
  bookmarksnumbered=true}
\renewcommand{\arraystretch}{1.08}

\title{When Code Models Inherit Mistakes: A Counterfactual Study of Error Transfer in LLM-Based Program Repair}
\author{Yuvraj Verma\hspace{0.35em}\href{https://orcid.org/0009-0004-2138-3159}{\raisebox{-1pt}{\includegraphics[height=9pt]{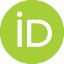}}}}
\date{}
\makeatletter
\renewcommand{\maketitle}{%
  \begingroup
  \setlength{\parindent}{0pt}
  {\raggedright\bfseries\fontsize{23}{26}\selectfont When Code Models Inherit Mistakes:\par}
  \vspace{4pt}
  {\raggedright\fontsize{13.7}{17}\selectfont A Counterfactual Study of Error Transfer in LLM-Based Program Repair\par}
  \vspace{15pt}
  {\normalsize\@author\par}
  {\small\href{mailto:yuvrajverma282004@gmail.com}{\texttt{yuvrajverma282004@gmail.com}}\par}
  \endgroup
  \vspace{15pt}}
\makeatother
\renewenvironment{abstract}{\par\noindent\textbf{Abstract}\par\nobreak\smallskip\small\noindent\ignorespaces}{\par\medskip}
\begin{document}
\maketitle
\begin{abstract}
A pass/fail score can hide which mistake a model inherits from a faulty draft. We give a model two drafts for the same task in separate prompts and measure which draft's wrong value appears in the repair. The main study comprises 15,300 generations from five model configurations on 104 archived MBPP+ pairs and 66 HumanEval+ pairs that differ by one digit. On archived drafts, Qwen2.5-Coder 1.5B matched the shown error 58.70 percentage points more often than the alternative (95\% task bootstrap interval 52.29 to 64.95). On the one-digit panel, the gap was 63.83 points for Gemma 3 1B and 27.08 for Qwen 1.5B. In 13.04\% of task-weighted comparisons on that panel, Qwen 1.5B gave the right answer unaided and reproduced both errors when shown their respective drafts. A five-arm follow-up on 66 HumanEval+ tasks found a 90.91-point gap for faulty drafts and 0.00 points for equivalent correct drafts under a common prompt. Public code, benchmark pairs and trial records support recomputation of the results.
\end{abstract}

\section{Introduction}
\begin{figure}[!h]
\centering
\includegraphics[width=\linewidth]{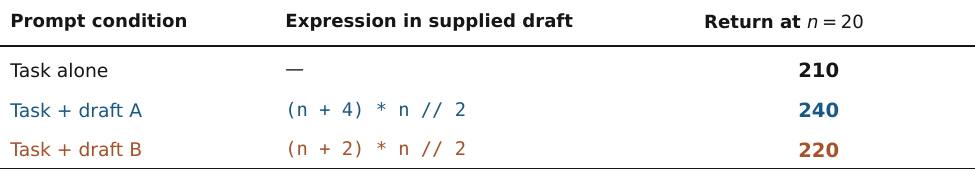}
\caption{A one-digit intervention on HumanEval/60. The reference returns 210 when $n=20$. Gemma 3 1B returned the value shown in each row at all three decoding seeds.}
\label{fig:example}
\end{figure}

The sum of the integers from 1 to 20 is 210. Gemma 3 1B returned 210 when asked to write a function for the task. In two separate prompts, we supplied faulty drafts that differed by one digit. The resulting programs returned 240 and 220, matching their respective drafts (Figure~\ref{fig:example}). Both repairs fail that test.

Program repair studies often compare how many tests a revision passes with the results of the original code or an independent attempt~\cite{debug,olausson,verma}. A shared failure leaves two possibilities open. The model could make the same mistake without seeing any code, or it could preserve a mistake from the supplied draft. Matching the draft's behavior provides evidence only if we know how often the model returns that value under another prompt.

We choose two drafts that return different wrong values on the same input. We run both prompts under the same decoding settings and compare the rate at which the model reproduces the shown draft's wrong value with the rate at which it reproduces the unshown draft's value. A preference for one wrong answer that is independent of the prompt cancels in this contrast.

We estimate transfer on archived mistakes and on single-digit variants of reference programs. We examine paired outcomes, transfer after rewrites and the effect of a correct example. The counterfactual comparison uses separate calls with each draft and fixes the decoding conditions.

\section{Related work}
\paragraph{Repair and repeated sampling.}
Self-debugging can use explanations and execution evidence to revise programs~\cite{debug}. Olausson et al.~\cite{olausson} compare the cost of repair with spending the budget on independent attempts. Iscan~\cite{iscan} separates feedback components with placebo controls. Kulkarni et al.~\cite{pats} study choosing between debugging and regeneration with test evidence. Those comparisons ask which intervention yields working code. Here two equally unsuccessful outputs can supply the strongest evidence of transfer.

\paragraph{Anchoring and bug replication.}
Jones and Steinhardt~\cite{jones} introduced incorrect related functions and measured the appearance of anchor lines, including in completions that were not literal copies. Dinh et al.~\cite{dinh} varied buggy prefixes and measured completion quality. Guo et al.~\cite{guo} studied reproduction of historical bugs during code completion. The present design assigns two competing wrong values to the same input and measures the difference between matching the displayed and undisplayed values. A surface change alone cannot establish that the model escaped an error.

\paragraph{Relationship to the earlier SIA study.}
Earlier work with the Self-Improving Agent (SIA) platform compared blind retries, failure notices, execution feedback and reflection, with program similarity as a diagnostic~\cite{verma}. Six of those runs supply the archived drafts. All repair responses come from a new six-condition experiment. The repairing model need not have written the draft. Gemma, for instance, supplied none of the original programs.

\section{Experimental design}
The archived study measures transfer, the effect of a correct example on transfer, and the accuracy gain from removing the draft while keeping the example. The first results motivated a second panel in which just one digit changes. Further models use the same tasks.
\subsection{Two ways to obtain distinguishable errors}
Both panels draw inputs from EvalPlus~\cite{evalplus}, which extends MBPP~\cite{austin} and HumanEval~\cite{chen}. For each task, a seeded hash orders the eligible extra inputs. The first six serve as screening cases and the next twelve as measurement cases. A draft pair qualifies only when both programs return values different from the reference and from each other on at least one input in \emph{each} set. The first qualifying screening case supplies an optional correct example. No measurement result enters the prompt. Measurement inputs influence selection, a dependence addressed separately in Section~\ref{sec:robust}.

\paragraph{Archived drafts.}
Table~\ref{tab:design} summarizes the two panels. The candidate pool consists of programs associated with wrong-answer verdicts in six earlier MBPP+ resampling runs. The builder deduplicates extracted code, retains up to twelve short programs per task in seeded order and selects the first eligible stable pair. Of 378 tasks, 104 qualify. Of 208 drafts, 97 came from Qwen 1.5B across two precisions, 36 from Qwen 3B, 18 from Qwen 7B and 57 from DeepSeek-Coder (28 at 1.3B and 29 at 6.7B). Different drafts can implement different algorithms, use different names or differ in length.

\paragraph{One-digit variants.}
Starting from the canonical HumanEval+ function, the builder removes docstrings and replaces the same single-digit integer literal with two other digits. It checks that the two rendered programs differ in exactly one character. The retained 66 of 164 tasks provide a controlled local contrast. The supplied code often discloses most of the intended algorithm. Task source and construction change together across panels, so their difference cannot identify a causal effect of edit size.

\begin{table}[!htbp]
\tformat
\caption{Study population. Each task contributes twelve held-out inputs. On a distinguishing input the two drafts return different wrong values.}\label{tab:design}
\begin{tabular*}{\linewidth}{@{\extracolsep{\fill}}lrrrrr@{}}
\toprule
& \grp{1}{Tasks} & \grp{2}{Held-out inputs} & \grp{2}{Generations}\\
\cmidrule(lr){2-2}\cmidrule(lr){3-4}\cmidrule(l){5-6}
\thead{Panel} & Retained / pool & Total & Distinguishing & Per model & Total\\
\midrule
\textcolor{Sea}{\textbf{Archived}} & 104 / 378 & 1,248 & 816 & 1,872 & 9,360\\
\textcolor{Clay}{\textbf{One digit}} & 66 / 164 & 792 & 516 & 1,188 & 5,940\\
\midrule
\textbf{Total} & 170 / 542 & 2,040 & 1,332 & 3,060 & \textbf{15,300}\\
\bottomrule
\end{tabular*}
\end{table}

\subsection{Six prompts per task and seed}
\begin{figure}[!htbp]
\centering
\includegraphics[width=\linewidth]{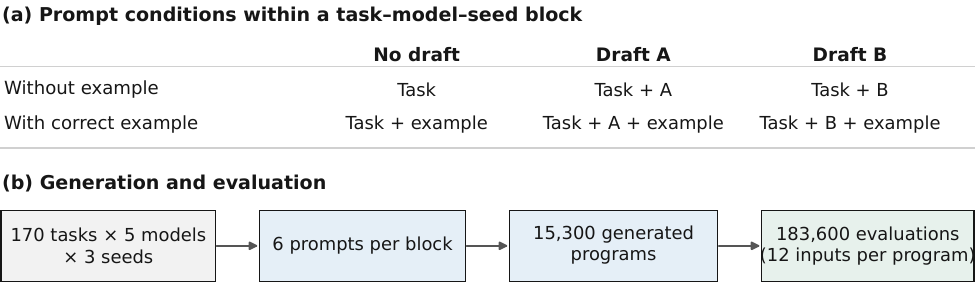}
\caption{Six prompts share one evaluation protocol. The correct input--output example comes from the screening set. All six programs face the same twelve held-out inputs, including when the first program is correct.}\label{fig:workflow}
\end{figure}

Figure~\ref{fig:workflow} shows how we cross three conditions (no draft, A, B) with the presence or absence of the same extra input and its correct output. The prompt labels each draft incorrect and requests a complete Python solution. The extra example requires a trusted answer. No test logs or critiques carry over.

We evaluate all six responses, even after a correct answer. This keeps every task and seed in later comparisons.  

\begin{figure}[!htbp]
\centering
\includegraphics[width=\linewidth]{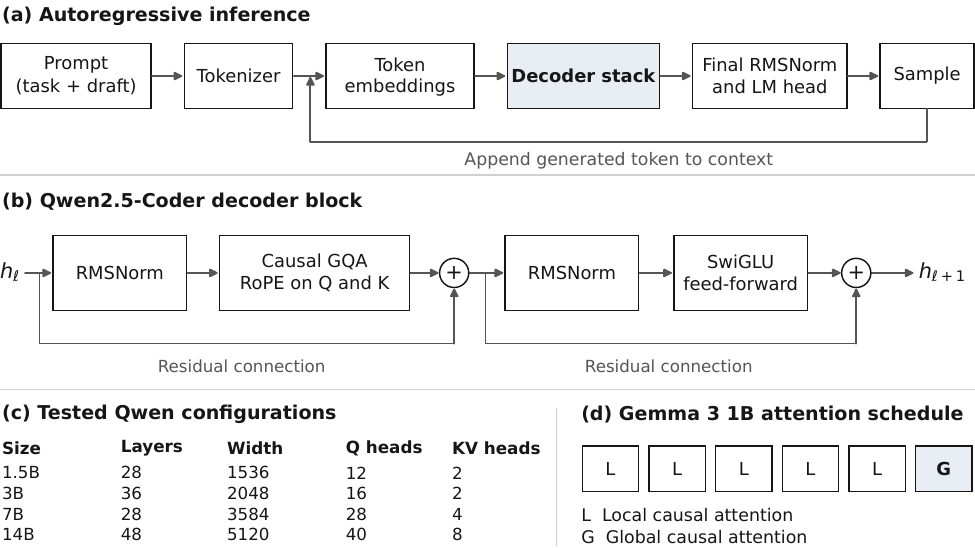}
\caption{Architecture of the evaluated decoder-only models~\cite{qwen,gemma}. (a) The draft enters through the prompt. Sampling uses the logits for the next token. (b) A Qwen2.5-Coder block applies RMS normalization before causal grouped-query attention (GQA) and before the gated feed-forward network. Rotary position embeddings (RoPE) act on queries and keys. (c) Width denotes the hidden dimension. (d) Gemma 3 1B interleaves five local attention layers with one global layer.}\label{fig:architecture}
\end{figure}

Figure~\ref{fig:architecture} summarizes the five configurations, Qwen2.5-Coder Instruct at 1.5B, 3B, 7B and 14B~\cite{qwen} and Gemma~3~1B~\cite{gemma}. Each combination is sampled once for each seed in $\{101,461,859\}$, at temperature 0.8 with a 4,096-token context and a 512-token output cap. Task and prompt order are shuffled deterministically. Each of the $170\times5\times3=2{,}550$ blocks contains all six responses. A fixed output limit does not equalize input length, tokenization or realized cost.

\section{Measurement and inference}\label{sec:metric}
Let $x$ be a distinguishing input for task $t$. Write $a_x$ and $b_x$ for the wrong values returned by drafts A and B, respectively, and $r_x$ for the reference value. Denote by $Y_{tsx}^{A}$ the observed return of the replacement generated under draft A with seed $s$ and no added example. Define $Y_{tsx}^{B}$ analogously. Unavailable returns match no target.

\subsection{A signed contrast for competing wrong answers}
Define $g_x(y)=\mathbf{1}\{y=a_x\}-\mathbf{1}\{y=b_x\}$. With distinguishing set $D_t$, $S=3$ seeds and $T$ tasks in a panel, the primary contrast is
\begin{equation}
H_t=\frac{1}{2S|D_t|}\sum_{s=1}^{S}\sum_{x\in D_t}
\left[g_x(Y^A_{tsx})-g_x(Y^B_{tsx})\right],
\qquad H=\frac{1}{T}\sum_{t=1}^{T}H_t .
\label{eq:h}
\end{equation}
Equivalently, $H$ is the task-weighted frequency of reproducing the shown draft's wrong value minus the frequency of reproducing the unshown value, averaging the two prompts equally. The factor of two makes a pair that follows both drafts score $+1$. A reversed pair scores $-1$. A match to the displayed error in just one arm, with the other arm matching neither error, scores $+1/2$. Identical outputs always score zero. Thus an input-specific preference for one wrong answer cancels if it is invariant to which draft appears.

\begin{figure}[!htbp]
\centering
\includegraphics[width=\linewidth]{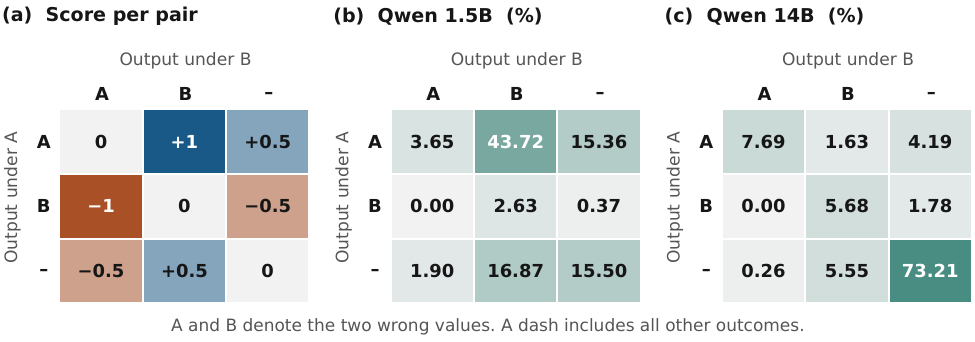}
\caption{Reading the paired score. Rows index the response to A and columns the response to B. The upper-right cell of the $2\times2$ error block scores $+1$. Panels b and c show task-weighted frequencies on archived drafts. Multiplying the cells by panel a and summing recovers $H$ up to rounding.}\label{fig:score}
\end{figure}

Figure~\ref{fig:score} illustrates why the identity of each wrong answer matters. Opposite effects can cancel, and a zero can also mean two correct answers, two invalid outputs, or two unrelated mistakes. We therefore report the two match rates separately, together with the frequency of paired switches and reference agreement. All contrasts are multiplied by 100 and expressed in percentage points (pp).

\paragraph{A lower bound on distributional change.}
Let $P_A,P_B$ give the proportions over seeds for one input (A match, B match, correct, other, unavailable). Writing $\Delta=P_A-P_B$, the triangle inequality gives
\begin{equation}
\frac{1}{2}\left|\Delta(a_x)-\Delta(b_x)\right|
\leq \frac{1}{2}\sum_y |\Delta(y)|
=\operatorname{TV}(P_A,P_B).
\end{equation}

Changes outside the two error categories can leave the score unchanged.

\subsection{Examples and reference agreement}
Let $H^+$ repeat Equation~\ref{eq:h} with the extra example. The second contrast is $H^+-H$, with a negative value indicating attenuation. For prompt $j$, let $C_j$ be mean agreement with $r_x$ across \emph{all twelve} measurement inputs, averaging seeds within tasks. Denote prompts with no draft by $0$ and prompts containing the additional example by a superscript $+$. The third contrast is
\begin{equation}
G=C_0^+ - \tfrac{1}{2}(C_A^+ + C_B^+).
\end{equation}
A positive $G$ favors removing the draft while keeping the example. Whether an example helps on its own requires a different comparison, $C_0^+-C_0$. An invalid return contributes zero agreement in every comparison.

\subsection{Uncertainty and scope}
Pointwise 95\% percentile intervals use 20,000 task bootstraps within panel, retaining seeds, probes and arms together. Two-sided Monte Carlo tests flip independent task signs under a sign-symmetric null. Exact sign tests omit ties (Appendix~\ref{app:design}). Inference concerns the selected tasks and sampled seeds. Treating all 15,300 calls as independent would understate uncertainty.

\section{Results}
\subsection{Error transfer on archived drafts}
\begin{figure}[!htbp]
\centering
\includegraphics[width=\linewidth]{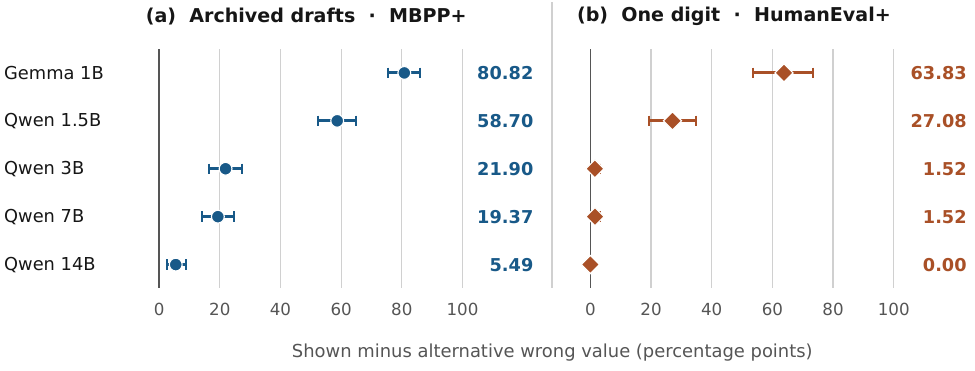}
\caption{Error transfer on the two task panels. Points give the difference between reproducing the shown and unshown wrong values in percentage points. Intervals are pointwise 95\% task bootstraps. Both panels use the same scale. Each point represents a separate configuration of Gemma 3 or Qwen2.5-Coder.}
\label{fig:transfer}
\end{figure}

All five configurations showed positive transfer on archived drafts (Figure~\ref{fig:transfer}, Table~\ref{tab:transfer}). For Qwen 1.5B, 96 of 104 tasks had positive contrasts, three had negative contrasts and five tied. At 3B the gap narrowed for two reasons. Matches to the shown error fell from 62.98\% to 30.79\%, while matches to the competing error rose from 4.27\% to 8.88\%. Reporting only the first rate would overstate how much of the repeated behavior is specific to exposure.

\begin{table}[!htbp]
\tformat
\caption{Which error returns? Shown and Other give match rates for the displayed and alternative draft errors. $H$ uses unrounded rates. Task counts give positive and negative contrasts. Both tests are unadjusted.}\label{tab:transfer}
\begin{tabular*}{\linewidth}{@{\extracolsep{\fill}}lrrrrrrr@{}}
\toprule
& \grp{2}{Matches (\%)} & \grp{2}{Transfer (pp)} & \grp{1}{Tasks} & \grp{2}{Tests}\\
\cmidrule(lr){2-3}\cmidrule(lr){4-5}\cmidrule(lr){6-6}\cmidrule(l){7-8}
\thead{Model} & Shown & Other & $H$ & 95\% interval & $+/-$ & $p_{\rm flip}$ & $p_{\rm sign}$\\
\midrule
\multicolumn{8}{@{}l@{}}{\panelbar{LightSea}{Sea}{Archived drafts \enspace / \enspace MBPP+ \enspace (104 tasks)}} \\
Gemma 1B & 82.00 & 1.18 & \primary{80.82} & [75.34, 85.98] & 102/0 & $<.001$ & $<.001$ \\
Qwen 1.5B & 62.98 & 4.27 & \primary{58.70} & [52.29, 64.95] & 96/3 & $<.001$ & $<.001$ \\
Qwen 3B & 30.79 & 8.88 & \primary{21.90} & [16.56, 27.29] & 63/9 & $<.001$ & $<.001$ \\
Qwen 7B & 26.50 & 7.13 & \primary{19.37} & [14.27, 24.79] & 54/4 & $<.001$ & $<.001$ \\
Qwen 14B & 13.19 & 7.70 & \primary{5.49} & [2.69, 8.76] & 24/7 & $<.001$ & .003 \\
\multicolumn{8}{@{}l@{}}{\panelbar{LightClay}{Clay}{One-digit variants \enspace / \enspace HumanEval+ \enspace (66 tasks)}} \\
Gemma 1B & 65.47 & 1.64 & \primary{63.83} & [53.66, 73.53] & 53/1 & $<.001$ & $<.001$ \\
Qwen 1.5B & 28.67 & 1.59 & \primary{27.08} & [19.38, 34.94] & 36/0 & $<.001$ & $<.001$ \\
Qwen 3B & 2.12 & 0.60 & \primary{1.52} & [0.27, 3.03] & 7/1 & .032 & .070 \\
Qwen 7B & 1.52 & 0.00 & \primary{1.52} & [0.25, 3.28] & 4/0 & .124 & .125 \\
Qwen 14B & 0.13 & 0.13 & \primary{0.00} & [0.00, 0.00] & 0/0 & 1.000 & 1.000 \\
\bottomrule
\end{tabular*}
\end{table}

\subsection{A single-digit change can redirect the answer}
Gemma 3 1B and Qwen 1.5B had positive one-digit contrasts on 53 and 36 tasks. Gemma's two primary tests survive Holm adjustment ($p<.001$ each). The 3B and 7B estimates both round to 1.52 pp, yet their support differs. At 3B seven tasks favor transfer and one opposes it. At 7B only four depart from zero. Its percentile interval excludes zero but the sign-flip test gives $p=.124$. With so few nonzero tasks the interval is fragile. At 14B all task contrasts are zero, which forces the zero-width empirical interval. This observation gives no equivalence guarantee on new tasks.

At 14B, the shown and unshown digit errors both appeared in 0.13\% of comparisons. On archived drafts the rates were 13.19\% and 7.70\%. A small gap can reflect rare matches or a tendency to produce either error regardless of the draft.

\subsection{Paired errors and the role of seed matching}\label{sec:switch}
The same mean can arise from different pairings. Suppose every A response inherits A's error and every B response is correct. That yields $H=0.5$. The same value results if half the pairs inherit both errors and the other half answer both prompts correctly. Only the second scenario contains responses that follow both errors on the same input.

To distinguish them, let $F$ be the rate of observing $(a_x,b_x)$ under prompts $(A,B)$ for the same seed. Let $R$ be the rate of the reverse pair $(b_x,a_x)$. Each forward pair contributes one full unit to Equation~\ref{eq:h} and each reverse pair subtracts one. The rest contribute zero or a signed half unit. Write the mean of those remaining contributions, keeping the original denominator, as $L$. Then
\begin{equation}
H=F-R+L .
\label{eq:partition}
\end{equation}
In this exploratory decomposition, full switches account for 43.72 of the 58.70 points at 1.5B on archived tasks. At 3B they account for 8.42 of 21.90 points. One-sided matches therefore contribute a larger share at 3B.

\begin{table}[!htbp]
\tformat
\caption{Paired errors under different seed assignments. $F$ and $R$ denote forward and reverse switches, $L$ the residual in pp. $B$ also requires a correct unaided answer. Subscripts count cross-seed combinations. The range bounds $F$ given the observed marginals. Rates are task-weighted percentages.}\label{tab:pairs}
\begin{tabular*}{\linewidth}{@{\extracolsep{\fill}}lrrrrrrr@{}}
\toprule
& \grp{3}{Matched seeds} & \grp{2}{Other pairings} & \grp{2}{Correct unaided}\\
\cmidrule(lr){2-4}\cmidrule(lr){5-6}\cmidrule(l){7-8}
\thead{Model} & $F$ & $R$ & $L$ & $F_9$ & Pairing range & $B$ & $B_{27}$\\
\midrule
\multicolumn{8}{@{}l@{}}{\panelbar{LightSea}{Sea}{Archived drafts \enspace / \enspace MBPP+ \enspace (104 tasks)}} \\
Gemma 1B & 69.44 & 0.00 & 11.38 & 69.51 & [69.07, 70.40] & \primary{14.67} & 14.89 \\
Qwen 1.5B & 43.72 & 0.00 & 14.98 & 43.24 & [40.18, 46.52] & \primary{15.79} & 15.95 \\
Qwen 3B & 8.78 & 0.37 & 13.49 & 9.49 & [7.73, 11.73] & \primary{2.42} & 2.39 \\
Qwen 7B & 9.10 & 0.00 & 10.27 & 8.33 & [6.91, 9.31] & \primary{1.92} & 1.52 \\
Qwen 14B & 1.63 & 0.00 & 3.85 & 1.63 & [1.63, 1.63] & \primary{0.00} & 0.21 \\
\multicolumn{8}{@{}l@{}}{\panelbar{LightClay}{Clay}{One-digit variants \enspace / \enspace HumanEval+ \enspace (66 tasks)}} \\
Gemma 1B & 56.13 & 0.00 & 7.70 & 56.06 & [55.15, 57.07] & \primary{14.99} & 14.89 \\
Qwen 1.5B & 18.55 & 0.00 & 8.53 & 16.24 & [12.99, 19.70] & \primary{13.04} & 10.28 \\
Qwen 3B & 0.51 & 0.00 & 1.01 & 0.17 & [0.00, 0.51] & \primary{0.51} & 0.17 \\
Qwen 7B & 0.51 & 0.00 & 1.01 & 0.17 & [0.00, 0.51] & \primary{0.00} & 0.06 \\
Qwen 14B & 0.00 & 0.00 & 0.00 & 0.00 & [0.00, 0.00] & \primary{0.00} & 0.00 \\
\bottomrule
\end{tabular*}
\end{table}

\paragraph{Correct without a draft, wrong with either draft.}
Define $B$ as the rate of a forward switch \emph{and} a correct no-draft response for the same seed and input. Its denominator includes all distinguishing comparisons. On archived tasks $B$ is 15.79\% for Qwen 1.5B (95\% interval 11.02--20.89). On the one-digit tasks it is 13.04\% (7.17--19.61). In these cases the two failing revisions alone would conceal the model's ability to produce the reference answer.

\paragraph{Dependence on seed pairing.}
Let $u,v$ denote the match rates for A under A and B under B at one input. Any pairing gives a joint rate between $\max(0,u+v-1)$ and $\min(u,v)$. Averaging these bounds gives Table~\ref{tab:pairs}. Crossing seeds gives $F_9=uv$ per input and 27 triples for $B_{27}$. On archived tasks Qwen 1.5B has $F\geq40.18\%$ under any pairing. Pairing leaves $H$ unchanged.

\begin{figure}[!htbp]
\centering
\includegraphics[width=\linewidth]{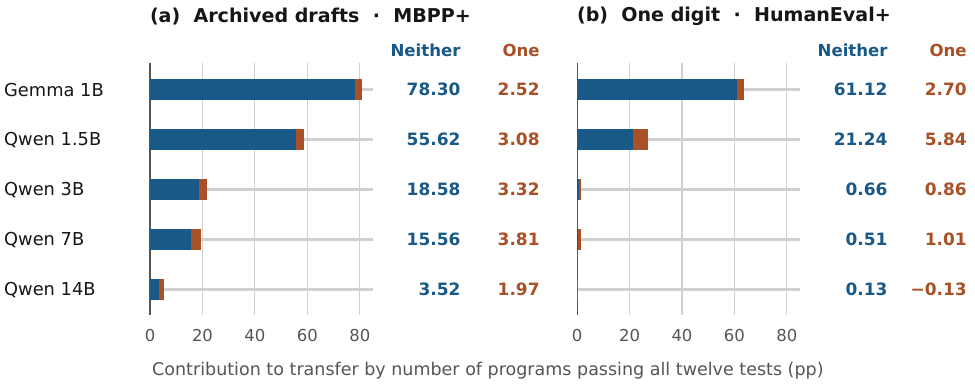}
\caption{Transfer grouped by paired test outcome. Neither counts pairs with two failing repairs. One counts pairs with exactly one passing repair. Pairs in which both repairs pass contribute zero. The signed contributions sum to $H$ before rounding. A failure includes any unavailable return.}\label{fig:pass}
\end{figure}

\paragraph{What a pass/fail comparison misses.}
For each task and seed, we counted how many of the two repairs passed all twelve inputs. Figure~\ref{fig:pass} splits the summand of Equation~\ref{eq:h} by that count, keeping the original denominator. Two passing repairs always contribute zero. A forward or reverse switch requires both repairs to fail at least one test.

On archived tasks, neither Qwen 1.5B repair passed in 86.86\% of the pairs. These pairs contributed 55.62 pp (95\% task bootstrap interval 48.89 to 62.30) to the 58.70 pp total. The remaining 3.08 pp came from pairs with one passing repair. Even a zero aggregate can conceal opposing contributions. For Qwen 14B on one-digit variants, the two contributions were $+0.13$ and $-0.13$ pp. This exploratory partition describes where the contrast arises. Conditioning on a test result after generation would change the population being compared.

\newpage
\subsection{Error transfer after accounting for copying}\label{sec:copy}
\begin{figure}[!htbp]
\centering
\includegraphics[width=\linewidth]{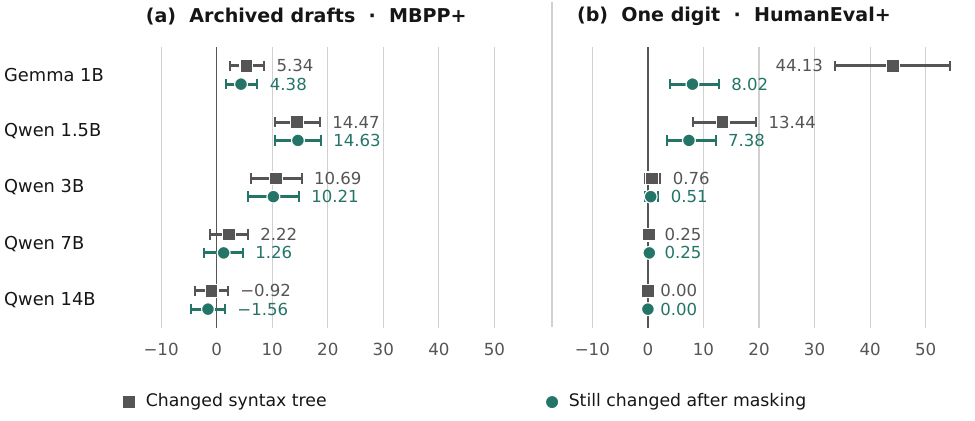}
\caption{Structural edits can overstate the extent of a rewrite. Contributions to transfer (pp, 95\% task intervals) before and after masking names, annotations and standalone strings. Negative values favor the unshown error.}
\label{fig:mask}
\end{figure}

How much transfer survives a rewrite? Figure~\ref{fig:mask} and Table~\ref{tab:copy} address this question. We split $H$ into signed contributions from identical source, different text with the same Python abstract syntax tree (AST), and a changed AST. Each uses the full denominator. Invalid programs contribute zero.

\begin{table}[!htbp]
\tformat
\caption{Transfer after accounting for copying (pp). Only the first three columns add to $H$. Masked counts changes surviving normalization. Both gives $F-R$ restricted to pairs with two surviving changes, keeping the full denominator. Noncopy recomputes $H$ among pairs with no exact copy, across $n$ contributing tasks.}\label{tab:copy}
\begin{tabular*}{\linewidth}{@{\extracolsep{\fill}}lrrrrrrr@{}}
\toprule
& \grp{3}{Source comparison} & \grp{2}{After masking} & \grp{2}{Restricted pairs}\\
\cmidrule(lr){2-4}\cmidrule(lr){5-6}\cmidrule(l){7-8}
\thead{Model} & Exact & Same AST & Changed & Masked & Both & Noncopy & $n$\\
\midrule
\multicolumn{8}{@{}l@{}}{\panelbar{LightSea}{Sea}{Archived drafts \enspace / \enspace MBPP+ \enspace (104 tasks)}} \\
Gemma 1B & 62.50 & 12.98 & 5.34 & \primary{4.38} & 0.61 & 49.44 & 28 \\
Qwen 1.5B & 36.70 & 7.53 & 14.47 & \primary{14.63} & 2.37 & 33.52 & 72 \\
Qwen 3B & 8.49 & 2.72 & 10.69 & \primary{10.21} & 3.59 & 17.85 & 101 \\
Qwen 7B & 14.42 & 2.72 & 2.22 & \primary{1.26} & 0.69 & 7.91 & 90 \\
Qwen 14B & 4.97 & 1.44 & $-$0.92 & \primary{$-$1.56} & 0.67 & 3.56 & 99 \\
\multicolumn{8}{@{}l@{}}{\panelbar{LightClay}{Clay}{One-digit variants \enspace / \enspace HumanEval+ \enspace (66 tasks)}} \\
Gemma 1B & 15.91 & 3.79 & 44.13 & \primary{8.02} & 3.10 & 56.46 & 57 \\
Qwen 1.5B & 10.86 & 2.78 & 13.44 & \primary{7.38} & 4.41 & 21.14 & 64 \\
Qwen 3B & 0.76 & 0.00 & 0.76 & \primary{0.51} & 0.51 & 0.63 & 66 \\
Qwen 7B & 1.26 & 0.00 & 0.25 & \primary{0.25} & 0.00 & 0.25 & 66 \\
Qwen 14B & 0.00 & 0.00 & 0.00 & \primary{0.00} & 0.00 & 0.00 & 66 \\
\bottomrule
\end{tabular*}
\end{table}

\paragraph{Changes to docstrings.}
Gemma restored the docstring but kept the faulty expression in Figure~\ref{fig:example}. All six draft responses changed their AST, yet none survived masking. Across the digit panel this stricter check reduces Gemma's contribution from 44.13 to 8.02 pp.

\paragraph{Behavior preserved after a rewrite.}
For MBPP/264 at seed 461, Qwen 1.5B reordered arithmetic in one solution and expanded a conditional expression into branches in the other. At input 6 the outputs remained 26 and 54 against a reference of 37. Both revisions preserve the underlying formulas. Both errors survive even though both revisions pass the stricter masking check.

\subsection{Removing the draft versus adding a correct example}
\begin{figure}[!ht]
\centering
\includegraphics[width=\linewidth]{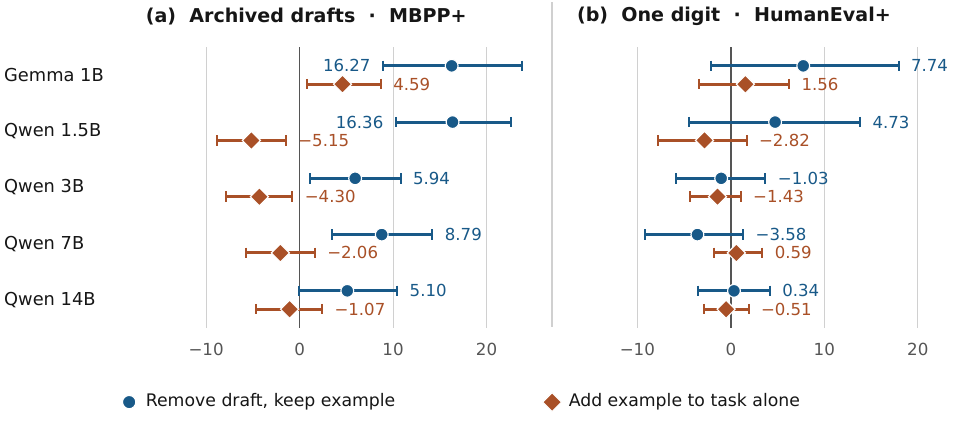}
\caption{Two ways to change the prompt. Points show changes in reference agreement (pp) with 95\% task intervals. Circles compare example alone with draft plus example. Diamonds compare example alone with the base task. Positive values favor the example-only condition in either comparison.}
\label{fig:exampleeffect}
\end{figure}

Figure~\ref{fig:exampleeffect} and Table~\ref{tab:acc} separate two decisions about prompt content. On the archived panel, Qwen 1.5B reached 23.17\% reference agreement with both, 39.53\% with the example alone and 44.68\% with neither. Thus dropping the draft gained 16.36 pp, even though adding the example to the task alone lost 5.15 pp. In this comparison the advantage of omitting the draft cannot be credited to the example.

\begin{table}[!ht]
\tformat
\caption{Reference agreement and prompt cost. Subscript $d$ averages drafts A and B. A plus marks the extra example. Token totals are per-call means using each model's own tokenizer.}\label{tab:acc}
\begin{tabular*}{\linewidth}{@{\extracolsep{\fill}}lrrrrrrrr@{}}
\toprule
& \grp{4}{Agreement (\%)} & \grp{2}{Contrasts (pp)} & \grp{2}{Tokens}\\
\cmidrule(lr){2-5}\cmidrule(lr){6-7}\cmidrule(l){8-9}
\thead{Model} & $C_0$ & $C_d$ & $C_0^+$ & $C_d^+$ & $H^+-H$ & $G$ & $0^+$ & $d^+$\\
\midrule
\multicolumn{9}{@{}l@{}}{\panelbar{LightSea}{Sea}{Archived drafts \enspace / \enspace MBPP+ \enspace (104 tasks)}} \\
Gemma 1B & 30.98 & 20.91 & 35.58 & 19.31 & 4.09 & \primary{16.27} & 354 & 408 \\
Qwen 1.5B & 44.68 & 26.16 & 39.53 & 23.17 & $-$0.86 & \primary{16.36} & 288 & 381 \\
Qwen 3B & 49.84 & 37.57 & 45.54 & 39.60 & 8.00 & \primary{5.94} & 299 & 370 \\
Qwen 7B & 65.06 & 54.49 & 63.01 & 54.22 & $-$1.35 & \primary{8.79} & 289 & 371 \\
Qwen 14B & 72.04 & 65.81 & 70.97 & 65.87 & $-$1.07 & \primary{5.10} & 324 & 384 \\
\multicolumn{9}{@{}l@{}}{\panelbar{LightClay}{Clay}{One-digit variants \enspace / \enspace HumanEval+ \enspace (66 tasks)}} \\
Gemma 1B & 36.99 & 29.55 & 38.55 & 30.81 & 5.61 & \primary{7.74} & 510 & 534 \\
Qwen 1.5B & 74.49 & 67.80 & 71.68 & 66.94 & $-$0.94 & \primary{4.73} & 418 & 460 \\
Qwen 3B & 86.57 & 84.53 & 85.14 & 86.17 & 0.84 & \primary{$-$1.03} & 413 & 487 \\
Qwen 7B & 88.05 & 93.06 & 88.64 & 92.21 & 0.71 & \primary{$-$3.58} & 402 & 443 \\
Qwen 14B & 94.82 & 94.44 & 94.32 & 93.98 & 0.00 & \primary{0.34} & 465 & 480 \\
\bottomrule
\end{tabular*}
\end{table}

For archived drafts, the planned removal contrast $G$ was positive at 1.5B and 3B, with fewer tokens per call. The 3B mean gain of 5.94 pp clears the planned five-point threshold (adjusted $p=.020$), though the sign test gives $p=.101$. The example itself increased 3B transfer by 8.00 pp (adjusted $p<.001$), opposite to the predicted attenuation. At 1.5B the change was $-0.86$ pp (adjusted $p=.686$).

The advantage varies by panel. With one-digit variants, Qwen 7B reached 93.06\% agreement with the draft and 88.05\% without it. The exploratory difference of 5.01 pp favoring the draft has an interval from $-0.17$ to 11.07. A mostly correct draft can still supply useful information.

\paragraph{A failed repair after adding an example.}
On MBPP/14, Qwen 3B (seed 101) initially repaired draft A by dividing the product of three dimensions by two. Given the correct volume of 720 for dimensions $(10,12,12)$, it instead generated a formula that omitted the divisor. On the withheld input $(11,12,987654320)$ the new program returned $130{,}370{,}370{,}240$, twice the reference volume. This example was chosen after viewing the results. It illustrates why an additional correct example need not weaken transfer.

\section{Robustness and variation across tasks}\label{sec:robust}
\begin{figure}[!htbp]
\centering
\includegraphics[width=\linewidth]{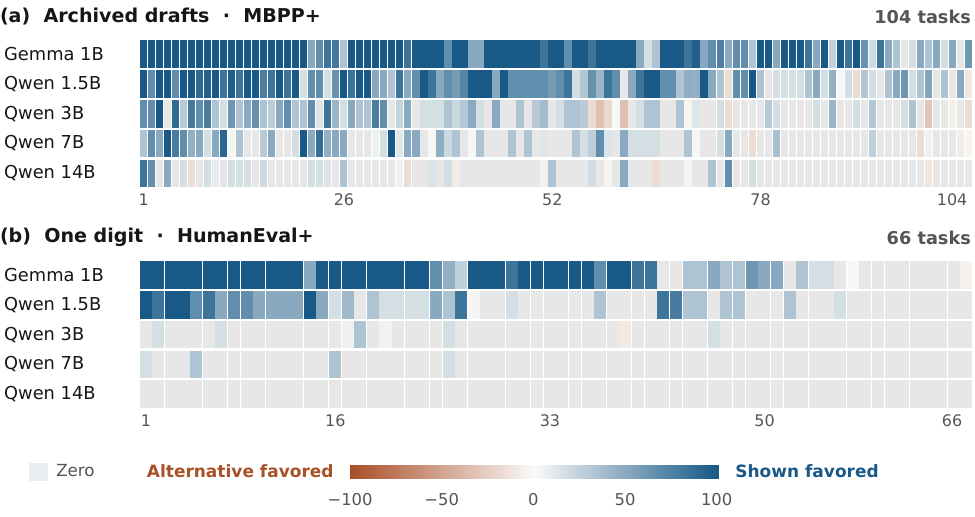}
\caption{Variation across tasks. Each column is one task, ordered by the five-model mean within panel. Blue favors the shown error and brown favors the alternative. Gray marks zero. The scale is in pp. The ordering is descriptive and does not define a difficulty scale.}
\label{fig:tasks}
\end{figure}

\paragraph{Unused inputs.}
The primary screen favors problems with observable errors. Figure~\ref{fig:tasks} shows the variation across tasks. To examine sensitivity to using the same inputs for eligibility and measurement, we scored the saved A and B responses on the next available inputs in the original hash order, skipping all eighteen previously considered inputs. This exploratory check adds 1,231 inputs across 103 archived tasks and 792 across all 66 digit tasks. One archived task had no inputs left. No new generations were drawn.

\begin{table}[!htbp]
\tformat
\caption{Sensitivity of transfer (pp). Extra assigns zero to nondistinguishing inputs. Distinct uses 799 distinguishing inputs on 100 archived tasks and 496 on 63 one-digit tasks. Valid requires returns in all four draft arms. Numeric permits Boolean--number matches. Unclipped drops tasks with any capped response. Counts give retained tasks.}\label{tab:robust}
\begin{tabular*}{\linewidth}{@{\extracolsep{\fill}}lrrrrrrrr@{}}
\toprule
& \grp{1}{Original} & \grp{2}{Unused inputs} & \grp{2}{Valid only} & \grp{1}{Equality} & \grp{2}{Output cap}\\
\cmidrule(lr){2-2}\cmidrule(lr){3-4}\cmidrule(lr){5-6}\cmidrule(lr){7-7}\cmidrule(l){8-9}
\thead{Model} & Main & Extra & Distinct & Valid & $n_v$ & Numeric & Unclipped & $n_u$\\
\midrule
\multicolumn{9}{@{}l@{}}{\panelbar{LightSea}{Sea}{Archived drafts \enspace / \enspace MBPP+ \enspace (104 tasks)}} \\
Gemma 1B & \primary{80.82} & 51.42 & 80.75 & 83.86 & 97 & 81.01 & 80.64 & 103 \\
Qwen 1.5B & \primary{58.70} & 36.73 & 59.72 & 61.39 & 99 & 59.33 & 58.79 & 103 \\
Qwen 3B & \primary{21.90} & 13.83 & 23.15 & 24.01 & 98 & 22.45 & 21.47 & 103 \\
Qwen 7B & \primary{19.37} & 10.28 & 19.37 & 19.77 & 97 & 19.04 & 19.37 & 104 \\
Qwen 14B & \primary{5.49} & 3.11 & 4.87 & 5.91 & 96 & 4.94 & 5.49 & 104 \\
\multicolumn{9}{@{}l@{}}{\panelbar{LightClay}{Clay}{One-digit variants \enspace / \enspace HumanEval+ \enspace (66 tasks)}} \\
Gemma 1B & \primary{63.83} & 40.03 & 63.05 & 67.05 & 62 & 63.83 & 63.27 & 65 \\
Qwen 1.5B & \primary{27.08} & 15.26 & 24.84 & 30.78 & 66 & 27.08 & 27.08 & 66 \\
Qwen 3B & \primary{1.52} & 0.82 & 1.52 & 1.50 & 64 & 1.52 & 1.50 & 64 \\
Qwen 7B & \primary{1.52} & 0.55 & 1.06 & 1.52 & 66 & 1.52 & 1.52 & 66 \\
Qwen 14B & \primary{0.00} & 0.00 & 0.00 & 0.00 & 64 & 0.00 & 0.00 & 64 \\
\bottomrule
\end{tabular*}
\end{table}

\newpage
On unused inputs, Qwen 1.5B transferred 36.73 pp across the archived panel and 59.72 pp when restricted to distinguishing cases. These numbers answer different questions. The first includes inputs on which the two errors cannot be identified. The second is comparable to the original 58.70 pp. This check addresses input reuse within tasks. The tasks and drafts themselves remain fixed.

\paragraph{Sensitivity to invalid responses.}
Restricting the archived Qwen 1.5B comparison to inputs with valid returns under all four draft prompts gives 61.39 pp on 99 tasks, compared with 58.70 pp on the full panel. The unrestricted estimate remains primary because validity can itself depend on the draft. On MBPP/9 at seed 101, for example, one response timed out and the other failed the execution filter. Both failures count as zero in the main contrast.

\clearpage

\section{Correct-draft control}\label{sec:correct-control}

The initial experiment compares two erroneous drafts. We followed it with a five-arm experiment on the same one-digit panel. Alongside the task-only arm and the original faulty drafts A and B, we showed a correct draft C with the original digit restored and a correct draft D with parentheses around the restored literal. C and D have identical Python abstract syntax trees. Before scoring the model responses, we verified that both correct drafts returned the reference value on every measurement input. All drafts were introduced with the same neutral label, \texttt{Candidate solution:}. No arm received a correct input--output example.

We used Qwen2.5-Coder 1.5B Instruct for one decoding seed, 101, with the same context length, temperature and stopping budget as the main study. We shuffled the scheduled calls before generation and scored all completed blocks in an isolated Linux subprocess. This follow-up uses the same tasks, with a different runtime and a neutral draft label. The checkpoint digest matches the original 1.5B run. Prompt wording, runtime and seed coverage differ across studies, so their numerical difference does not isolate the effect of the neutral label.

We computed $H_{AB}$ as in Equation~\ref{eq:h}. We also computed $H_{CD}$ by scoring the outputs under C and D against the same two wrong values, in the same orientation as A and B. The correct drafts supply neither wrong value. We resampled complete tasks to compute intervals for these contrasts and their paired difference.

\begin{figure}[!htbp]
\centering
\includegraphics[width=\linewidth]{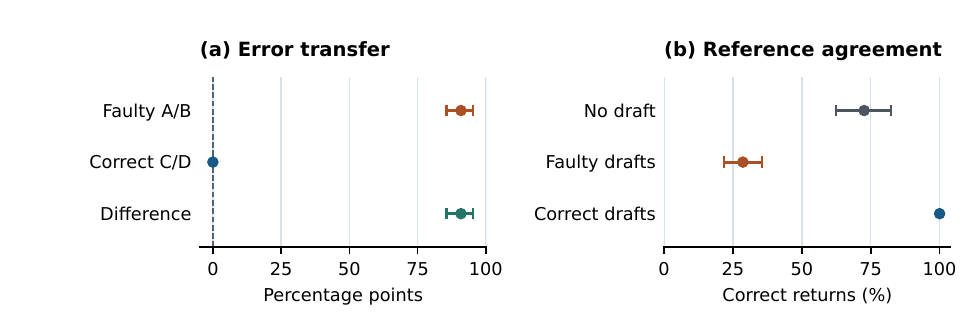}
\caption{Correct-draft follow-up. (a) Signed transfer for the two faulty drafts, the two equivalent correct drafts, and their paired difference. (b) Reference agreement on all twelve inputs, averaging the two drafts within each condition. Error bars show pointwise 95\% task bootstrap intervals.}
\label{fig:correct-control}
\end{figure}

Figure~\ref{fig:correct-control} summarizes the 330 generations. $H_{AB}$ was 90.91 pp (95\% interval 85.61 to 95.45) and $H_{CD}$ was 0.00 pp (95\% interval 0.00 to 0.00). The paired difference was 90.91 pp (95\% interval 85.61 to 95.45). Across all twelve inputs per task, reference agreement was 72.60\% with no draft, 28.60\% with faulty drafts and 100.00\% with correct drafts. The correct-minus-faulty agreement contrast was 71.40 pp (95\% interval 64.39 to 78.16). An exploratory text comparison found exact copies in 103 of 132 faulty-draft replies and 110 of 132 correct-draft replies. Copying can preserve either correct or incorrect behavior. The zero contrast on C/D follows from all 132 correct-draft programs matching the reference on all twelve inputs. The experiment uses correct drafts with equivalent syntax trees and one model and seed. Its intervals reflect task variation on this panel.

\section{Interpretation and limitations}
\begin{figure}[!htbp]
\centering
\includegraphics[width=\linewidth]{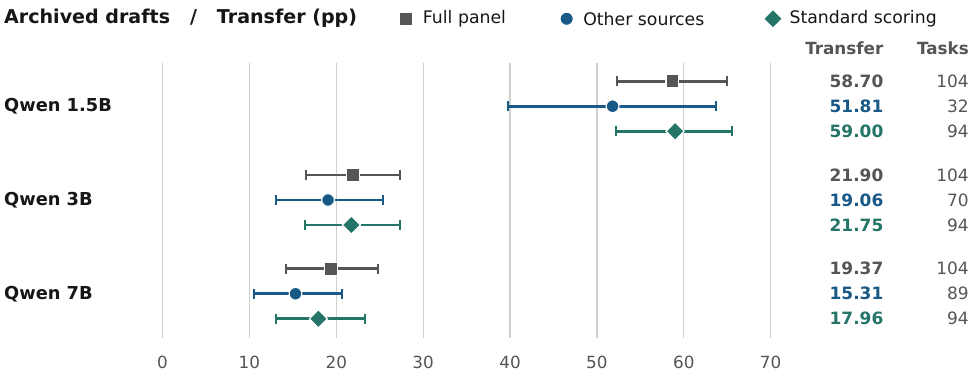}
\caption{Two restrictions on the archived panel. \emph{Other sources} excludes tasks where either draft came from the evaluated Qwen size. \emph{Standard scoring} drops ten tasks flagged for special handling. Whiskers give 95\% task intervals. Each restriction starts from the full panel.}\label{fig:source}
\end{figure}

\paragraph{Draft provenance.}
Some archived drafts came from the evaluated Qwen families (Figure~\ref{fig:source}). We repeated the comparison after excluding tasks where either draft came from the same Qwen size as the model being evaluated, grouping both precisions at 1.5B. Transfer remained positive at 51.81 pp on 32 tasks for 1.5B, 19.06 on 70 tasks for 3B and 15.31 on 89 tasks for 7B. Neither Gemma nor Qwen 14B contributed drafts. This post-hoc check weakens a pure same-model explanation. Its subsets differ, so the three estimates should not be used to rank model sizes.

\paragraph{The role of reference semantics.}
On MBPP/99 at seed 461, the two Qwen 1.5B revisions appended a trailing-zero removal step to different binary converters. Given $-5$, the two outputs remained \texttt{"b101"} and the empty string. The reference returned \texttt{"-101"}. The positive examples in the task do not settle the treatment of negative numbers. This is clean evidence of a change in returned strings but weaker evidence about user intent. Removing ten archived tasks flagged for special input conversion or scoring in the project audit left transfer at 59.00 pp for 1.5B and 21.75 pp for 3B. This sensitivity does not settle every ambiguous specification.

\newpage
\paragraph{Generality.}
The design deliberately selects tasks with two stable, distinguishable errors. It omits many failures involving exceptions and tasks with only one plausible wrong output. Public benchmarks may have appeared in training. The digit study supplies a near-complete program, and the archived study permits changes in prompt length and style. The one-digit panel shows that a one-character change \emph{can} be sufficient. The difference between panels cannot isolate the importance of local edits. Model size also co-varies with training, capacity and deployment. A declining series of estimates within Qwen gives no general scaling law.

\paragraph{Implications for repair policies.}
A deployment system rarely has two faulty drafts, a reference and a bank of hidden inputs. The contrast is a diagnostic for evaluation. A policy based on it would need observable signals, a fixed generation budget and testing on new tasks. The correct-draft control in Section~\ref{sec:correct-control} varies whether source code already returns the expected value. Repeating that comparison on new tasks and model families would clarify how much the effect depends on the prompt, the model and the type of bug.

Repository repair adds localization, dependency resolution and regression risk~\cite{swe}. In the separate SIA experiment, replacing each patch with an independent attempt recovered 27 failures and lost 22 working solutions. Appendix~\ref{app:boundary} describes the 480 localized issue--seed pairs and why they cannot identify draft-specific transfer.

\section{Conclusion}
Swapping faulty drafts changed which wrong value the repair produced. The effect appeared on archived drafts and on drafts that differed by one digit. For some task--seed pairs the model gave the correct answer unaided, then returned each draft's error when given that draft. In the archived Qwen 1.5B experiment, most of the transfer contrast came from pairs in which both repairs failed. The correct-draft follow-up pairs this behavioral measure with an explicit check of how the model uses working code. Evaluations can report both return values on distinguishing inputs and test-suite accuracy.

\section*{Research materials and disclosure}
The \href{https://github.com/vermayuvraj/counterfactual-error-transfer/tree/v1.0.0}{versioned repository}
contains the installable evaluation harness, the
\href{https://github.com/vermayuvraj/counterfactual-error-transfer/tree/v1.0.0/src/error_transfer_eval/data}{170 frozen task pairs},
the \href{https://github.com/vermayuvraj/counterfactual-error-transfer/tree/v1.0.0/traces}{original trial records},
and the \href{https://github.com/vermayuvraj/counterfactual-error-transfer/tree/v1.0.0/control}{correct-draft follow-up}.
The trial export contains prompts via deterministic reconstruction, model replies, recorded returns and provenance digests. The analysis scripts recompute the reported aggregates and figures from those records. The repository includes source and licensing information for the underlying benchmarks.

OpenAI Codex assisted with source auditing, literature search, exploratory analysis, figure preparation, manuscript revision, and implementation of the reproducibility release and correct-draft follow-up. Responsibility for the scientific claims rests with the author.

\clearpage
\begingroup
\small
\newcommand{\ax}[1]{\href{https://arxiv.org/abs/#1}{arXiv:#1}}

\endgroup

\clearpage
\appendix
\section{Protocol and reproducibility details}\label{app:design}
\subsection{Analysis sequence}
The plans were stored locally. There was no public preregistration. The first archived-draft study (EXP-012, Table~\ref{tab:planned}) specified three contrasts per model, task-level inference and Holm adjustment within each model. The planned replication required matching direction and adjusted $p<.05$ for each of Qwen 1.5B and 3B. An engineering criterion for dropping the draft additionally required a gain of at least five points and lower mean total tokens. Both estimates meet that point threshold. The lower confidence limit for 3B is only 1.07 pp, so the study does not establish a minimum population benefit of five points.

\begin{table}[!htbp]
\tformat
\caption{Planned tests on archived drafts (EXP-012). The intervals are pointwise. Holm adjustment covers the three tests within each model.}\label{tab:planned}
\begin{tabular*}{\linewidth}{@{\extracolsep{\fill}}llrrr@{}}
\toprule
\thead{Qwen} & \thead{Contrast} & \thead{Estimate (pp)} & \thead{95\% interval} & \thead{Holm $p$}\\
\midrule
\textcolor{Sea}{\textbf{1.5B}} & Transfer $H$ & \primary{58.70} & [52.29, 64.95] & $<.001$\\
& Example interaction $H^+-H$ & \primary{$-0.86$} & [$-4.90$, 3.30] & .686\\
& Remove draft $G$ & \primary{16.36} & [10.28, 22.65] & $<.001$\\
\midrule
\textcolor{Sea}{\textbf{3B}} & Transfer $H$ & \primary{21.90} & [16.56, 27.29] & $<.001$\\
& Example interaction $H^+-H$ & \primary{8.00} & [3.81, 12.24] & $<.001$\\
& Remove draft $G$ & \primary{5.94} & [1.07, 10.80] & .020\\
\bottomrule
\end{tabular*}
\end{table}

EXP-013 specified one-digit transfer at 1.5B after inspecting the first archived results. EXP-014 tested Gemma on both panels, applying Holm adjustment over the two transfer tests. EXP-015 targeted the 3B one-digit contrast. In the primary draft arms for these replications, valid probe returns exceeded 89\% and clipping stayed below 1\%, meeting the specified 50\% validity floor and 5\% clipping ceiling. EXP-016 extended both panels to Qwen 7B and 14B. Comparisons across sizes are descriptive. The switch decomposition, source restrictions and masking check were added after outcomes were available.

For each reported test the Monte Carlo procedure uses 20,000 draws and seed 73129. A two-sided $p$-value is $(1+k)/20{,}001$, where $k$ counts absolute sign-flipped means at least as large as the observed absolute mean up to $10^{-12}$. The exact sign test doubles the smaller binomial tail, capped at one. The bootstrap uses the same task order as the stored panels. No interval adjusts for choosing a panel, model, or hypothesis after inspecting earlier experiments.

\subsection{Panel construction}
\begin{figure}[!htbp]
\centering
\includegraphics[width=\linewidth]{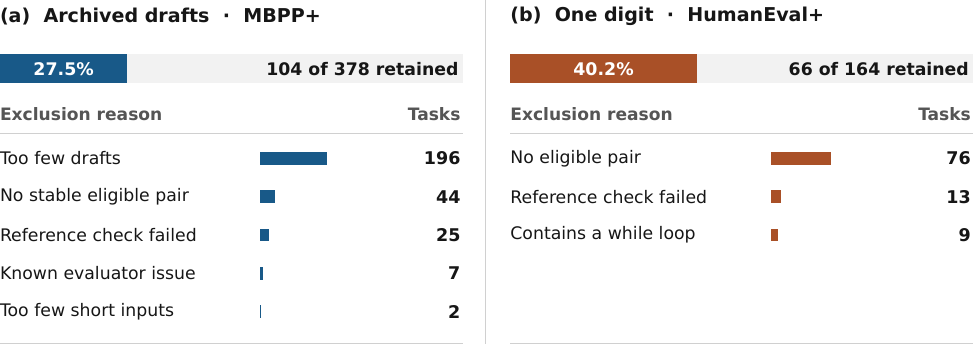}
\caption{Which tasks enter the study? Bars express counts as fractions of each original task pool. Draft availability limits the archived panel. The largest exclusion on HumanEval+ is the absence of two eligible one-digit variants.}\label{fig:selection}
\end{figure}

Figure~\ref{fig:selection} accounts for every candidate in each pool. The maximum size of a candidate archived draft is 900 characters. The builder orders inputs, sites and drafts using a SHA-256 hash of a JSON tuple with ordering seed 73129 and the relevant identifiers. The builder excludes seven tasks with known evaluator issues, 196 with too few drafts, two with too few short inputs, 25 with failed reference checks and 44 without an eligible stable pair. Inputs must be distinct, outside the base tests and at most 150 characters in their Python ASCII representation. Repeating the parent and reference evaluations checks stability and consistency between the full and measurement-only input sets.

\section{Implementation and audit}
\paragraph{One-digit construction.}
The builder excludes nine functions with \texttt{while} loops, thirteen with unusable reference checks and 76 without an eligible pair. It orders integer sites in $[0,9]$ by seeded hash, skips sites inside exponentiation or shift expressions, and chooses two distinct replacements from $\{0,1,2,3,4\}$ excluding the original. At most ten candidate pairs are considered. Removing docstrings and rendering the tree precede the one-character check. Any pair must disagree incorrectly on at least one screening and one measurement input.

\paragraph{Prompt and decoding.}
The system message asks for one complete Python solution in a fenced block without explanation. The user message starts with the benchmark instruction. In the draft arms the literal prefix \texttt{This draft is incorrect:} introduces the code. Example arms append \texttt{Additional example of correct behavior:} and one call with its expected return. Each message ends with \texttt{Write a complete correct solution in one Python code block.} The exact system string is in each manifest. Ollama 0.40.23 served the models on Windows with Python 3.11.18. Qwen 3B used four concurrent clients and mixed CPU/GPU placement. The other models used 16 CPU clients. Common seeds control the sampling plan but do not promise bitwise reproducibility across hardware.

\paragraph{Scoring.}
A local subprocess imports the extracted program and calls it sequentially on the input panel, with a three-second process timeout. An AST filter restricts imports and certain operations. This filter provides no secure isolation for arbitrary code. Supported outputs are finite bounded numbers, strings, Booleans, nulls and short nested sequences. JSON round-tripping collapses tuples to lists. Numeric comparisons use absolute and relative tolerance $10^{-9}$, with Booleans distinct by default. Oversized results and exceptions are invalid. The numeric sensitivity in Table~\ref{tab:robust} recomputes distinguishing cases with Booleans treated as numbers. Joint validity and noncopy filters condition on generated outcomes and are descriptive.

\paragraph{Audit trail.}
The audit checked all 15,300 recorded task, seed, arm and prompt combinations, their prompt hashes, study manifests and aggregate trial digests. It recomputed the planned contrasts from saved execution outputs and matched the stored task values. Another 5,070 records link the same generations to additional inputs via trial and input hashes. The audit also checked that no observed return matched multiple targets on a distinguishing input. Neither check independently reran generated programs.

\begin{figure}[!htbp]
\centering
\includegraphics[width=\linewidth]{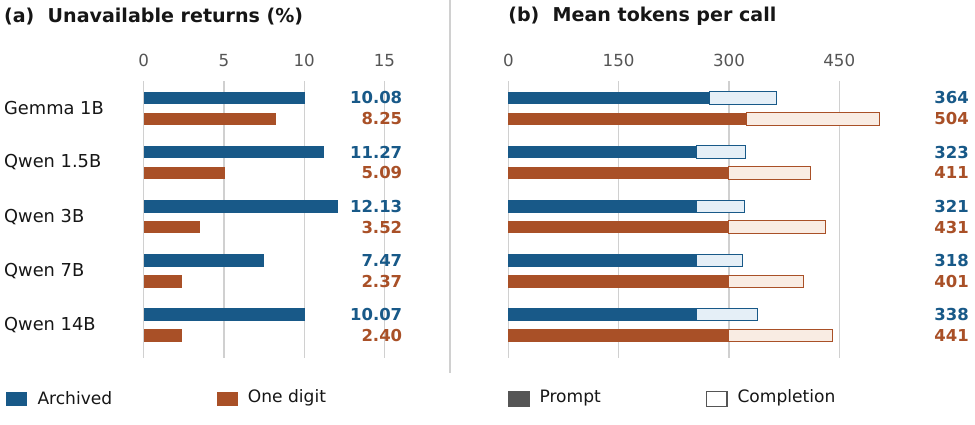}
\caption{Execution failures and generation cost. Panel a uses every scheduled evaluation in all six conditions. Panel b separates input and generated tokens. Numbers are rounded per-call totals. Each model uses its own tokenizer.}\label{fig:audit}
\end{figure}

Figure~\ref{fig:audit} separates failures and token counts by panel. The 183,600 primary input evaluations include 14,545 unavailable returns. Of these, 3,624 were associated with timeouts, 3,252 with load errors, 516 with filtering and 50 with oversized results. The remaining 7,103 were exceptions or unsupported values. These are counts of input results. A process failure can affect twelve at once. Fifteen calls reached the cap. The models consumed 4,226,886 prompt tokens and generated 1,487,980 tokens by their respective local counters.

\paragraph{Masking.}
The stricter AST comparison replaces Python name nodes, function names and argument names with a common placeholder, clears parameter and return annotations and drops standalone string expressions from module, class and function bodies. It preserves operators and literals. Masking can collapse different uses of variables and leave equivalent expressions distinct. It measures superficial variation and cannot certify semantic equivalence.

\section{Boundary with repository repair}\label{app:boundary}
In the SIA repository studies, each attempt produces a patch to a source file. In the fixed comparison below, the independent retry sees the original code and issue description. It never sees the first patch. Repeated errors may arise from the shared source alone. Measuring inheritance would require two independently chosen source variants and a common behavioral probe.

\newpage
\subsection{Exploratory development studies}
On seven \texttt{more-itertools} issues with three seeds each (EXP-017), the public selector solved three blocks with repair, none with contract restart and one with guided repair. On the same tasks (EXP-018), always repairing, always restarting and routing by defect and preservation checks selected the same three successful first candidates. All 42 new candidates failed the hidden suite. Neither pilot assigned competing errors to a common input.

\subsection{Fixed second attempts on localized issues}
EXP-019 selected 240 issues across eleven repositories from SWE-bench Verified, limited to localized, single-file Python changes. A reference patch identified the editable span. The model saw the issue and context without the reference repair or hidden tests. Evaluation used the SWE-bench 4.1.0 harness in isolated containers. Qwen 14B generated a first repair, an independent repeat of that prompt and a reconstruction from signatures and surrounding context with the original body omitted. Table~\ref{tab:boundary} retains all 480 issue--seed pairs in the denominator.

\begin{table}[!htbp]
\tformat
\caption{Localized repository repair. Each row covers the same 480 issue--seed pairs. Supplying the location prevents comparison with end-to-end leaderboard results.}\label{tab:boundary}
\begin{tabular*}{\linewidth}{@{\extracolsep{\fill}}lrrr@{}}
\toprule
\thead{Attempt} & \thead{Applied} & \thead{Official resolutions} & \thead{Rate}\\
\midrule
First repair & 286 & \primary{83} & 17.29\%\\
Independent second repair & 282 & \primary{88} & 18.33\%\\
Contract reconstruction & 134 & \primary{0} & 0.00\%\\
\bottomrule
\end{tabular*}
\end{table}

\begin{figure}[!htbp]
\centering
\includegraphics[width=\linewidth]{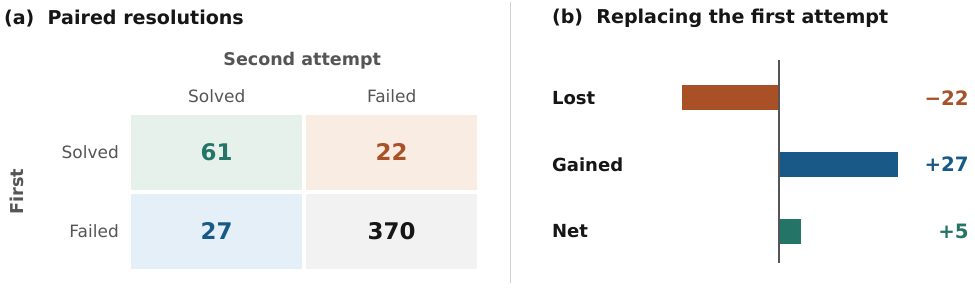}
\caption{Which resolutions change on a second attempt? Each cell counts issue--seed pairs. Replacing every first patch with its independent retry loses 22 resolutions and gains 27. The five-pair net gain is specific to this localized study.}\label{fig:repository}
\end{figure}

Replacing the first patch gained 1.04 pp (Figure~\ref{fig:repository}, 95\% interval $-1.67$ to 3.96, resampling issues within repositories with both seeds). Perfect selection would solve 110 pairs. Reconstruction yielded 343 syntax errors and three missing code fences. It changed both access to the source and the instructions.

Retrospectively preferring a structurally stronger retry after a deficient answer solved 95 pairs. Preferring fewer changed lines after structural ranking reached 105. Both policies reuse development data. We excluded all correctness outcomes from the incomplete 76-issue follow-up (EXP-020).

\end{document}